\documentclass[11pt,a4paper]{article}

\usepackage[T1]{fontenc}
\usepackage{lmodern}
\usepackage[margin=1in,top=1.04in,bottom=1.02in,headheight=14pt,headsep=16pt,footskip=30pt]{geometry}
\usepackage{amsmath,amssymb,amsthm,mathtools,bm,mathrsfs}
\usepackage{booktabs,array,caption,graphicx,xcolor,microtype}
\usepackage{enumitem,fancyhdr,needspace}

\usepackage[numbers,square,sort&compress]{natbib}
\definecolor{linkink}{RGB}{20,60,102}
\usepackage[unicode,colorlinks=true,allcolors=linkink,bookmarksnumbered=true,bookmarksdepth=2]{hyperref}
\hypersetup{pdftitle={How Many Balanced Bipartitions Can Be Maximally Entangled?},pdfauthor={Wanchen Zhang, Zicheng Han, Xiande Zhang}}
\newcommand{\Tr}{\operatorname{Tr}}
\newcommand{\Qex}{Q_{\mathrm{ex}}}
\newcommand{\Qr}{Q^D_{\mathrm{ex},\varepsilon}}
\newcommand{\eps}{\varepsilon}
\newcommand{\F}{\mathbb F}
\newcommand{\tr}{\operatorname{Tr}}
\newcommand{\E}{\mathbb E}
\newtheorem{lemma}{Lemma}[section]
\setlist{itemsep=2pt,topsep=3pt}
\allowdisplaybreaks[2]
\renewcommand{\thetable}{\Roman{table}}
\makeatletter
\renewcommand\section{\@startsection{section}{1}{\z@}%
  {-3.2ex plus -.6ex minus -.2ex}{1.5ex plus .2ex}{\normalfont\Large\bfseries}}
\renewcommand\subsection{\@startsection{subsection}{2}{\z@}%
  {-2.5ex plus -.5ex minus -.2ex}{1ex plus .2ex}{\normalfont\large\bfseries}}
\renewcommand\paragraph{\@startsection{paragraph}{4}{\z@}%
  {1.65ex plus .35ex minus .15ex}{-.65em}{\normalfont\normalsize\bfseries}}
\renewcommand{\maketitle}{%
  \thispagestyle{plain}
  \begin{center}
    {\LARGE\bfseries \@title\par}
    \vspace{13pt}
    {\large \@author\par}
    \vspace{6pt}
    {\small
    $^1$Hefei National Laboratory, University of Science and Technology of China,\\
    Hefei 230088, China\par
    \vspace{2pt}
    $^2$School of Mathematical Sciences, University of Science and Technology of China,\\
    Hefei 230026, China\par}
    \vspace{6pt}
    {\footnotesize
    \href{mailto:wanchenz@mail.ustc.edu.cn}{\texttt{wanchenz@mail.ustc.edu.cn}}\quad
    \href{mailto:hzcqj2020@mail.ustc.edu.cn}{\texttt{hzcqj2020@mail.ustc.edu.cn}}\quad
    \href{mailto:drzhangx@ustc.edu.cn}{\texttt{drzhangx@ustc.edu.cn}}\par}
  \end{center}}
\makeatother
\title{How Many Balanced Bipartitions\\Can Be Maximally Entangled?}
\author{Wanchen Zhang$^{1}$,\enspace Zicheng Han$^{2}$,\enspace and\enspace Xiande Zhang$^{2,1}$}
\date{}
\begin{document}
\linespread{0.98}\selectfont
\pdfbookmark[0]{Main text}{article}
\maketitle

\begin{abstract}
Across how many balanced bipartitions can a single pure state be maximally entangled? The largest possible fraction is the normalized quantum extremal number. We prove that for both even and odd numbers of qubits this fraction converges to $c_4=\prod_{j\ge 1}(1-4^{-j})\simeq68.85\%$. The same limit holds for any vanishing relative purity tolerance. A sequence of stabilizer states asymptotically attains the bound for arbitrary pure states. In the Hayden--Preskill model, we fix the message sites and choose one unitary before sampling the outputs. The decoder holds the early radiation and knows which outputs were collected. As the message and the remaining black hole both grow, the optimal fraction of output sets permitting perfect recovery tends to $c_4$ for message-sized sets and to $4c_4/3\simeq91.81\%$ with one extra qubit. One sequence of Clifford unitaries attains both limits. We also determine the quantum memory needed to attain the limit in sequential emission and derive bounds for erasure correction and Pauli superdense coding.
\end{abstract}

\section{Introduction and main results}
An absolutely maximally entangled (AME) state is maximally entangled across every cut, enabling teleportation, secret sharing~\cite{helwig} and quantum encoding~\cite{pastawski,goyeneche}. Beyond six qubits no AME state exists~\cite{scott,huber}. Can the fraction of balanced cuts falling short of maximal entanglement nevertheless tend to zero?

For $n=2k+\delta$ qubits, $\delta\in\{0,1\}$, a balanced cut separates $k$ qubits from $k+\delta$. It is maximally entangled exactly when the $k$-qubit marginal is maximally mixed. Building on four- and seven-qubit results~\cite{higuchi,huber}, Zhang \emph{et al.}~\cite{qex} defined $\Qex(n,k)$ as the maximum number of such marginals in one pure state. This quantum extremal number gives the optimal fraction
\begin{equation}
 g_n=\frac{\Qex(n,k)}{\binom nk}.
 \label{eq:def}
\end{equation}
For even $n$, both halves have identical spectra. Counting each cut twice preserves the fraction.

At four, six, and eight qubits, $g_n$ equals $2/3$, $1$, and $4/5$, respectively~\cite{higuchi,scott,qex,finitecomp}. In the earlier combined preprint (\href{https://arxiv.org/abs/2608.13907v3}{version~3} of Ref.~\cite{finitecomp}), we established the even-qubit limit and obtained bounds for odd numbers of qubits. Version~4 focuses on finite systems. Here we give a self-contained proof of the common limit of $g_{2k}$ and $g_{2k+1}$ and show that it persists under any vanishing relative purity tolerance.

Going from $2k$ to $2k+1$ doubles the dimension available for mutually orthogonal images under Pauli operators, weakening the counting bound. Can this raise the limiting fraction? We answer by tracking which Pauli correlations survive successive random site deletions.

\subsection{The exact limit}
Writing $g_n^{\mathrm{stab}}$ for the optimum over pure stabilizer states, we find for both parities
\begin{equation}
 \lim_{n\to\infty}g_n=\lim_{n\to\infty}g_n^{\mathrm{stab}}
 =c_4\equiv\prod_{j=1}^{\infty}(1-4^{-j}).
 \label{eq:law}
\end{equation}
The minimum fraction of imperfect cuts therefore tends to $1-c_4\simeq31.15\%$ for either parity.

Along one sequence of stabilizer states, the fraction of perfect cuts tends to $c_4$ and the ratio of the mean purity~\cite{facchi} to its minimum tends to one. Yet asymptotically minimizing the largest relative purity excess forces the fraction of perfect cuts to vanish.

For approximate $k$-uniformity, every $k$-body marginal must be nearly maximally mixed~\cite{guo,ningScott,ningShadow}. The optimal fraction meeting any vanishing relative purity tolerance still tends to $c_4$.

Can a black hole release a message in almost any set of outputs as large as the message itself? In the Hayden--Preskill model~\cite{hayden}, an $a$-qubit message is maximally entangled with a reference $R$, and the old black hole is maximally entangled with the early radiation $B'$. A unitary acts on the $k$ qubits of the message and the old hole. An observer holding $B'$ collects $a$ outputs $D$ and knows their positions. The reference and the remaining hole $C$ then contain $a+(k-a)=k$ qubits, exactly half of the full system. Both $R$ and $C$ are individually maximally mixed, so decoupling them makes their joint state maximally mixed. Perfect recovery from $DB'$ is equivalent to maximal mixing of this half~\cite{yoshida}.

Fixing the message sites tests only $\binom{k}{a}$ of the $\tfrac12\binom{2k}{k}$ balanced cuts, a vanishing fraction. The global limit in Eq.~\eqref{eq:law} alone therefore leaves the question open. We bound the fraction within this restricted family and determine how it changes with each extra output qubit (Sec.~\ref{sec:mainhp}).

\section{Counting maximally entangled cuts}

\subsection{Extending a partial set}
For a pure state $\psi$, call a $k$-set $A$ good if its marginal $\rho_A=I/2^k$. Fix $k-r$ sites $S$, $1\le r\le k$. An $r$-set $J\subseteq S^c$ is a good extension if $S\cup J$ is good. We bound their fraction uniformly in $S$ as $r\to\infty$. Averaging over $S$ gives the global fraction since each $A$ contains $\binom kr$ choices of $S$.

Without a good extension the bound is immediate. Otherwise $\rho_S=I/K$ with $K=2^{k-r}$, and the Schmidt decomposition reads
\begin{equation}
 |\psi\rangle=\frac1{\sqrt K}\sum_{a=1}^K |a\rangle_S |c_a\rangle_{S^c}.
 \label{eq:schmidt}
\end{equation}
The orthonormal vectors $|c_a\rangle$ span a subspace $C$. Let $\mathcal P(J)$ denote Pauli strings supported within $J$, ignoring phases. For a good extension $J$ and distinct $E,F\in\mathcal P(J)$, maximal mixing on $S\cup J$ and tracelessness of $E^\dagger F$ give
\begin{equation}
 \langle c_a|E^\dagger F|c_b\rangle
 =K\langle\psi|(|a\rangle\langle b|\otimes E^\dagger F)|\psi\rangle=0.
 \label{eq:orth}
\end{equation}
The $4^r$ mutually orthogonal images $EC$ fill $\mathcal H_{S^c}$ of dimension $2^\delta4^rK$ for even $n$, and half of it for odd $n$.

Join sites in $S^c$ if they share a good extension. For $r=2$ the edges are exactly the good extensions. In a clique $T$ of size $t\ge2$, Eq.~(\ref{eq:orth}) makes the images under the identity and all $3t$ single-site Paulis mutually orthogonal. For $n=2k$ and $r=2$,
\begin{equation}
 \underbrace{C}_{K}\ \oplus
 \bigoplus_{i\in T}\underbrace{(X_iC\oplus Y_iC\oplus Z_iC)}_{3K}
 \ \subseteq\ \underbrace{\mathcal H_{S^c}}_{16K}.
 \label{eq:sum}
\end{equation}
The quantum Hamming bound~\cite{gottesman} gives $1+3t\le16$, hence $t\le5$, attained by a six-qubit AME state. In general $1+3t\le2^\delta4^r$. Weighted counting with these clique bounds gives the sharp even limit and also handles recovery (Secs.~\ref{app:1} and~\ref{app:5.3} of the Supplemental Material).

\Needspace{11\baselineskip}
\subsection{Pauli supports for both parities}
The extra qubit doubles the dimension available in the clique bound. To see what both parities have in common, extend $S$ by $r+1$ sites. The resulting $k+1$ sites have only $k+\delta-1$ sites in their complement. The Schmidt rank is at most $2^{k+\delta-1}<2^{k+1}$, so the larger marginal cannot be maximally mixed. Deleting one site can restore maximal mixing only if it removes every nontrivial Pauli correlation on these $k+1$ sites. We track which correlations survive the deletion.

To do so, use the relative purity excess $D_A=2^{|A|}\Tr\rho_A^2-1$ as sites are added or removed. For $E\in\mathcal P(S^c)$ and $Y\subseteq S^c$, define
\begin{equation}
 w_S(E)=\sum_{P\in\mathcal P(S)}|\langle P\otimes E\rangle_\psi|^2,\quad
 Z(Y)=\sum_{E\in\mathcal P(Y)}w_S(E).
 \label{eq:w}
\end{equation}
Expanding the marginal in the Pauli basis and using equality of complementary purities gives
\begin{equation}
 \begin{aligned}
 Z(Y)&=1+D_{S\cup Y}\\
     &=2^{2(|Y|-r)-\delta}(1+D_{(S\cup Y)^c}).
 \end{aligned}
 \label{eq:dim}
\end{equation}
Nonnegative weights make $D_A$ monotone under inclusion. Adding a site shrinks the complement in Eq.~(\ref{eq:dim}), so for $i\notin S\cup Y$,
\begin{equation}
 Z(Y)\ge2\ \ (|Y|=r+1),\qquad Z(Y\cup\{i\})\le4Z(Y).
 \label{eq:growth}
\end{equation}

Since $w_S(I)=1+D_S=1$, a good $J$ with $Z(J)=1$ cannot contain the support of any nonidentity $E$ with $w_S(E)>0$. Forbid only such supports of size at most $b=(3/4+\eta)r$, where $0<\eta<1/4$. The surviving family $\mathcal F$ is closed under subsets and includes every good extension. Write $f_s$ for the surviving fraction of $s$-sets.

Why does a cutoff just above $3r/4$ suffice? Let $H(Y)$ be the part of $Z(Y)$ from supports larger than $b$ and $M_s$ the mean of $H(Y)/Z(Y)$ over uniform $s$-sets. Deleting a uniform site preserves each large support with probability at most $1-b/s$. The denominator retains at least a quarter of its value by Eq.~(\ref{eq:growth}). The remaining set is uniform, so for $r+2\le s\le(1+\eta)r$,
\begin{equation}
 M_{s-1}\le4(1-b/s)M_s\le M_s/(1+\eta).
 \label{eq:tail}
\end{equation}
Iterating from $M_{\lfloor(1+\eta)r\rfloor}\le1$ gives $M_{r+1}=o(1)$. Every surviving $(r+1)$-set has $H(Y)/Z(Y)=1-1/Z(Y)\ge1/2$ by Eq.~(\ref{eq:growth}), so $f_{r+1}\le2M_{r+1}=o(1)$.

\subsection{Double counting across adjacent layers}
To turn $f_{r+1}=o(1)$ into a bound on $f_r$, we relate three consecutive layers. Fix $1\le s\le r$ with $r-s$ bounded and put $N=|S^c|\ge2s$. Among ordered pairs $(A,B)$ of $s$-sets differing by one site, what fraction $\beta_s$ have $A$ retained and $B$ excluded?

\emph{By union.} Fix an $(s+1)$-set $Y$. A fraction $d=d(Y)$ of its $s+1$ deletions leave a retained set. Thus $(s+1)^2d(1-d)$ of the $s(s+1)$ ordered pairs with union $Y$ qualify.\par
\emph{By intersection.} Fix an $(s-1)$-set $X$. A fraction $u=u(X)$ of its $N-s+1$ additions yield a retained set. Thus $(N-s+1)^2u(1-u)$ of the $(N-s)(N-s+1)$ pairs with intersection $X$ qualify.\par
Each pair has a unique union and a unique intersection. Averaging the two fractions uniformly over $Y$ and $X$, respectively, gives
\begin{equation}
 \beta_s=\frac{s+1}{s}\mathbb E[d(1-d)]=\frac{N-s+1}{N-s}\mathbb E[u(1-u)].
 \label{eq:pair}
\end{equation}
Since $N\ge2s$, $\mathbb E[d(1-d)]\le\mathbb E[u(1-u)]$.

Both operations yield a uniform $s$-set, so $\mathbb E d=\mathbb E u=f_s$. When $Y\in\mathcal F$, $d=1$, contributing $f_{s+1}$ to $\mathbb E d$. Otherwise fix any forbidden support in $Y$. A successful deletion must hit it, so $d\le a_s=b/(s+1)$. Also, $u=0$ outside $\mathcal F$, so Cauchy--Schwarz gives $f_s^2\le f_{s-1}\mathbb E u^2$. Thus, for $f_{s-1}>0$,
\begin{equation}
 \begin{aligned}
 \mathbb E[d(1-d)]&\ge(1-a_s)(f_s-f_{s+1}),\\
 \mathbb E[u(1-u)]&\le f_s-f_s^2/f_{s-1}.
 \end{aligned}
 \label{eq:up}
\end{equation}

Consider any sequence of states and sets $S$ with $r\to\infty$. If $\limsup f_r>0$, work along a subsequence attaining it. Then $f_s\ge f_r$ stays bounded away from zero for $s\le r$. Set $\gamma_s=f_s/f_{s-1}$. Comparing the bounds in Eq.~(\ref{eq:up}) and dividing by $f_s$ gives
\begin{equation}
 1-\gamma_s\ge(1-a_s)(1-\gamma_{s+1}).
 \label{eq:ratio}
\end{equation}
Since $\gamma_{r+1}=o(1)$ and $a_{r-j+1}\to3/4+\eta$ at fixed $j$, each step retains at least a fraction $1/4-\eta-o(1)$ of the preceding deficit. Iterating for fixed $j\ge1$ gives $\limsup \gamma_{r-j+1}\le1-(1/4-\eta)^j$. For fixed $m$, use $f_r=f_{r-m}\prod_{j=1}^m\gamma_{r-j+1}$ and $f_{r-m}\le1$ to obtain
\begin{equation}
 \limsup f_r\le\prod_{j=1}^{m}[1-(1/4-\eta)^j].
 \label{eq:prod}
\end{equation}
The fraction of good extensions is bounded by $f_r$ for every $\eta$. As $\eta\downarrow0$, the factors become $3/4,15/16,63/64,\ldots$. Letting $m\to\infty$ bounds the good extension fraction by $c_4+o(1)$ uniformly in the state and $S$. Averaging over $S$ proves the upper bound for both parities.

\subsection{A matching stabilizer construction}
For $2k$ qubits choose a uniformly random labeled Hermitian self-dual code $L\subset\mathbb F_4^{2k}$. Its codewords label a maximal commuting family of Pauli strings~\cite{calderbank}. A joint eigenstate has a maximally mixed marginal on $A$ exactly when no nonzero codeword is supported there. For a fixed half $A$, projection of $L$ onto the coordinates in $A^c$ must then be invertible. Thus $L$ is the graph of a linear map from $A^c$ to $A$, and self-duality makes the map unitary. Dividing the number of unitary maps by the number of self-dual codes~\cite{harada} gives the probability that $A$ is good (Sec.~\ref{app:2}),
\begin{equation}
 p_k=\prod_{j=1}^k\frac{1-(-1/2)^j}{1+2^{1-2j}}\longrightarrow c_4.
 \label{eq:lower}
\end{equation}
The odd-indexed factors cancel the first $\lceil k/2\rceil$ denominator factors. The remaining denominator tends to one. Some stabilizer state thus achieves at least $p_k$.
On $2k+2$ qubits, label each balanced cut by the $k$ sites $A$ accompanying a fixed site $i$. These label all balanced cuts after measuring and discarding $i$. If $\rho_{A\cup\{i\}}$ was maximally mixed, $\rho_A$ remains so for either computational-basis outcome. Thus $g_{2k+1}\ge g_{2k+2}$. At zero tolerance the same inequality transfers an upper bound for odd sizes to the next even size. Measurement also preserves stabilizer states, giving $g_{2k+1}^{\mathrm{stab}}\ge g_{2k+2}^{\mathrm{stab}}\ge p_{k+1}$ and proving Eq.~(\ref{eq:law}).

\section{Purity tolerances and optimality}

\subsection{Vanishing purity tolerance}
For a uniform $k$-set $A$, put $g_n(\eps)=\max_\psi\Pr_A(D_A\le\eps)$, so $g_n(0)=g_n$. The robust quantum extremal number is $\Qr(n,k)=\binom nk g_n(\eps)$~\cite{finitecomp}. For every $\eps_n\ge0$ with $\eps_n\to0$,
\begin{equation}
 \lim_{n\to\infty}g_n(\eps_n)=c_4.
 \label{eq:robust}
\end{equation}
The stabilizer lower bound still applies. Now call $J$ good if $D_{S\cup J}\le\eps=\eps_n$. Equations~(\ref{eq:w})--(\ref{eq:tail}) hold unchanged, so $M_{r+1}=o(1)$. For a good $J$,
\begin{equation}
 Z(J)-w_S(I)=D_{S\cup J}-D_S\le\eps .
 \label{eq:twirl}
\end{equation}
Small positive weights thus need not exclude a set. For each nonidentity $E$ supported on at most $b$ sites, independently mark its support with probability $1-e^{-\lambda w_S(E)}$. A set $Y$ survives if it contains no marked support, an event of probability $\exp[-\lambda(Z(Y)-w_S(I)-H(Y))]$. Taking $\lambda=(\eps+1/r)^{-1/2}$ gives $\lambda\to\infty$ and $\lambda\eps\to0$. Each good $J$ survives with probability at least $e^{-\lambda\eps}=1-o(1)$.

Conversely, assume a good extension exists, so $w_S(I)\le1+\eps$. On all but a fraction $4M_{r+1}=o(1)$ of the $(r+1)$-sets, $H(Y)\le Z(Y)/4$. The weight eligible for marking is then at least $3Z(Y)/4-w_S(I)\ge1/2-\eps$. Let $f_s$ now include the average over the marks. Then
\begin{equation}
 f_{r+1}\le4M_{r+1}+e^{-\lambda(1/2-\eps)}=o(1).
 \label{eq:mark}
\end{equation}
Use common marks within each pair. Equation~(\ref{eq:pair}) and the deletion bound hold for each realization. Cauchy--Schwarz over $X$ and the marks gives Eq.~(\ref{eq:up}) for the averaged fractions. The good fraction is at most $e^{\lambda\eps}f_r$. Taking the same limits in Eq.~(\ref{eq:prod}) and averaging over $S$ proves Eq.~(\ref{eq:robust}).

\subsection{Fixed purity tolerance}
The asymptotic threshold for all cuts to qualify is the dimension ratio $\theta=2^{-\delta}$, equal to $1$ for even $n$ and $1/2$ for odd $n$. For fixed $0\le\eps<\theta$, $\limsup_{k\to\infty}g_{2k+\delta}(\eps)<1$, with upper bound $c_4+O(\eps)$ as $\eps\downarrow0$ (Sec.~\ref{app:8}). For $\eps>\theta$, Haar purity moments~\cite{giraud} give $g_{2k+\delta}(\eps)=1$ for all sufficiently large $k$ [Eq.~\eqref{eq:haar-all}]. The case $\eps=\theta$ remains open.

At $\eps=0.6$, all cuts can thus qualify for large odd systems, whereas Eq.~\eqref{eq:fixed} with $m=1$ gives $\limsup_{k\to\infty}g_{2k}(0.6)\le15/16$.

\subsection{Optimizing the count and the mean purity}
At eight qubits a single state can maximize the count and minimize the mean purity. Maximizing the count on ten qubits raises the mean purity to $9/8$ of its minimum. Minimizing the mean on twelve reduces the maximum count from 720 to 540~\cite{finitecomp}. Does this conflict persist as the system grows?

Write $X=\Pr_A(D_A=0)$ for the perfect fraction and $\bar D=\mathbb E_A D_A=2^k\mathbb E_A\Tr\rho_A^2-1$ for the mean defect. Tracking Pauli supports under random deletions gives $\min_\psi\bar D\to\theta$ [Eq.~\eqref{eq:defect-limits}]. For either parity, a single sequence of pure stabilizer states achieves both optima asymptotically,
\[
 X\to c_4,\qquad \bar D\to\theta.
\]
In our code ensemble the two optimality gaps are nonnegative and vanish in expectation, hence jointly in probability [Eq.~\eqref{eq:joint-code}]. Asymptotically minimizing the mean does not fix $X$. For Haar-random states, $\bar D\to\theta$ in probability yet $X=0$ almost surely.

\subsection{The cost in the worst cut}
Along any jointly optimal sequence, the imperfect cuts account for only $31.15\%$ of all cuts in the limit but carry the entire defect. Their conditional mean satisfies $\bar D/(1-X)\to\theta/(1-c_4)$. The extra qubit halves this mean while leaving the limiting perfect fraction unchanged.

Can one also minimize $D_{\max}=\max_A D_A$? Its minimum tends to $\theta$, just like the minimum mean. Yet $\bar D\le(1-X)D_{\max}$, so $X\to c_4$ alone forces $\liminf D_{\max}\ge\theta/(1-c_4)$. Conversely, $D_{\max}\to\theta$ forces $X\to0$ [Eq.~\eqref{eq:worst-vs-fraction}].

\section{Quantum memory for sequential emission}
How much memory does a source need to emit a state with the optimal fraction of perfect cuts, one qubit at a time? An open-boundary matrix product state (MPS) of bond dimension $\chi$ has Schmidt rank at most $\chi$ across every prefix~\cite{scholl}. Write $G_n^{\mathrm{chain}}(\chi;\eps)$ for the optimum under this constraint and $G_n(\chi;\eps)$ when only the cut after site $k$ is constrained.

A $k$-set $A$ defines a walk $H_j=2|A\cap[j]|-j$, where $[j]$ is the first $j$ sites. For a good cut, the larger part $X$ of a split prefix has rank at least $2^{|X|-\delta}/(1+\eps)$ by purity and at most $\chi 2^{j-|X|}$ by partial trace. Thus $|H_j|\le h=\lfloor\log_2[\chi(1+\eps)]\rfloor+\delta$ at constrained prefixes. For a $2k$-qubit chain with $\chi=2$ and $\eps<1$, every even prefix must split equally. Adjacent Bell pairs realize all $2^k$ choices of one site per pair.

For either parity let $\log_2\chi_k/\sqrt{k}\to\alpha$ and $\eps_k\to0$. Then
\begin{align}
 G_n(\chi_k;\eps_k)&\to c_4\operatorname{erf}(\alpha),\nonumber\\
 G_n^{\mathrm{chain}}(\chi_k;\eps_k)&\to c_4 K(\alpha),\label{eq:mps}\\
 K(\alpha)&=\sum_{z\in\mathbb Z}(-1)^z e^{-z^2\alpha^2}
 \quad(0<\alpha<\infty).\nonumber
\end{align}
Here $\operatorname{erf}$ is the error function, $K(0)=0$, and $K(\infty)=1$. At $\alpha=1$, restricting only the middle bond gives $c_4\operatorname{erf}(1)\simeq58.02\%$.

Consider a source with $m$ memory qubits initially in a pure state. Each step emits a photon by an arbitrary isometry, and the memory decouples at the end. Once emitted, a photon never interacts with the source again. Only the memory carries correlations to later photons, so the Schmidt rank is at most $2^m$ after \emph{every} emission. Conversely, the source can generate every open-boundary MPS with that bond bound~\cite{schon} (Sec.~\ref{app:3}). For $m\sim\sqrt{k}$ the optimal fraction is therefore $c_4K(1)\simeq20.70\%$. The unrestricted limit $c_4$ is attainable precisely when $m/\sqrt k\to\infty$.

The walk lies in the band at the middle step with limiting probability $\operatorname{erf}(\alpha)$ and throughout with probability $K(\alpha)$. To see the factor $c_4$, take $r\to\infty$ with $r=o(\sqrt k)$. If one extension qualifies, all lie in the band widened by $2r$, as they exchange at most $r$ sites. This widening is negligible, and the local fraction is at most $c_4+o(1)$.

For the lower bounds with $0<\alpha<\infty$, join independent self-dual codes across interfaces of width $t\sim\alpha\sqrt k$. Each join has rank at most $2^t$. For the chain take $t=\lfloor\log_2\chi_k\rfloor-1$. Moving a cut one site into a two-qubit interior block at most doubles the rank, so $2^{t+1}\le\chi_k$ suffices. For walks well inside the band, the last block excludes all nonzero codewords supported on $A$ with probability tending to $c_4$. Both limits persist if a single approximating state satisfies the rank constraints with squared overlap bounded away from zero (Secs.~\ref{app:3} and \ref{app:4}).

\section{Erasure, scrambling, and communication}

\subsection{Erasure correction}
Encode half a Bell pair into $2k-1$ shares and erase $k-1$~\cite{finitecomp}. Exact recovery with jointly maximally mixed erased shares for every input is equivalent to maximal mixing on the reference and erased shares together~\cite{grassl,cleve}. Each cut has one side containing the reference, so $\Qex(12,6)=720$ gives a sharp maximum of 360 patterns out of $\binom{11}{5}=462$.

Let an isometry $V$ encode $\ell\ge1$ qubits into $2t+\ell+\delta$ shares. Its Choi state includes $\ell$ reference qubits $R$, so $k=t+\ell$. For a uniform set $E$ of $t$ erased shares, the criterion is $D_{R\cup E}=0$. Even if $\ell$ grows with $t$,
\begin{equation}
 \lim_{t\to\infty}\max_{V^\dagger V=I}\Pr_E(D_{R\cup E}\le\eps_t)=c_4
 \quad(\eps_t\to0).
 \label{eq:erase}
\end{equation}
Erasure patterns are the $t$-site extensions of $R$, giving the upper bound. Averaging over $R$ in the stabilizer construction yields an isometry attaining at least the global good fraction (Sec.~\ref{app:5}). Positive tolerance tests Choi purity without prescribing a recovery error.

\subsection{Scrambling}
For a $k$-qubit unitary $U$, choose $a$ inputs $A$ with reference $R$ and $a$ outputs $D$ with complement $C$. With the remaining inputs independently maximally mixed, $\rho_{RC}$ is the Choi state of the channel from $A$ to $C$. Thus $C$ reveals nothing about $A$ exactly when $\rho_{RC}=I/2^k$. The infinite-temperature Pauli-averaged out-of-time-order correlator then attains $4^{-a}$ since $4^a\overline F_{A,D}-1=D_{R\cup C}$~\cite{hosur,ding}. Varying $(A,D)$ over $1\le a<k$ tests every $k$-set except the two maximally mixed full sides. Reshaping an optimal state across a good cut attains $\Qex(2k,k)-2$ minima. The optimal fraction tends to $c_4$ even at vanishing relative tolerance (Sec.~\ref{app:5.2}).

\subsection{Recovery at a fixed message location}\label{sec:mainhp}
The message $A$ is maximally entangled with $R$, and the early radiation $B'$ purifies the maximally mixed old hole. Perfect recovery is equivalent to decoupling $R$ from the remaining hole $C$~\cite{hayden,yoshida}. Hayden and Preskill bounded the mean decoupling error for Haar-random evolution~\cite{hayden}. For random Clifford evolution, Yoshida found perfect recovery with probability $1-O(4^{-s})$ for large output overhead $s$~\cite{yoshida}. Hashizume \emph{et al.} numerically tracked R\'enyi mutual information in a fast-scrambling circuit~\cite{hashizume}.

Fix the $a$ input sites $A$ of a $k$-qubit unitary and choose $U$ before sampling a uniform set $D$ of $a+s$ outputs. Its complement $C$ has $k-a-s$ qubits. Knowing $D$, the decoder acts deterministically on $DB'$. Let $F_{\rm opt}(U,D)$ be the maximum squared fidelity of the recovered message and $R$ with their original maximally entangled state. Since $R$ and $C$ are individually maximally mixed and $|RC|=k-s$, we have $F_{\rm opt}=1$ exactly when $\rho_{RC}=I/2^{k-s}$.

\Needspace{10\baselineskip}
For fixed integer $s\ge0$, as $a,k-a-s\to\infty$ and $\eta_k\ge0$ tends to zero,
\begin{equation}
 \max_U\Pr_D[F_{\rm opt}\ge1-\eta_k]
 \longrightarrow L_s=\prod_{j=s+1}^\infty(1-4^{-j}).
 \label{eq:hp}
\end{equation}
At $s=0$, the tested cut is balanced and $L_0=c_4\simeq68.85\%$. Collecting one extra output reduces $|RC|$ to $k-1$ and removes the first factor of the product, giving $L_1=4c_4/3\simeq91.81\%$. These are fractions of output sets that meet the fidelity requirement. The decoder may depend on the set, while the unitary is common to all sets.

For the upper bound we fix all but $r$ sites of $C$ and count completions using only output sites. Vanishing recovery error need not give vanishing relative purity defect in growing dimension. Instead $F_{\rm opt}\ge1-\eta_k$ implies $2^{-(k-s)}(\Tr\sqrt{\rho_{RC}})^2\ge1-2\eta_k$. This overlap bound allows us to restrict the clique argument to output sites (Sec.~\ref{app:5.3}).

At $s=0$, for any $U$, at least a fraction $1-c_4-o(1)$ of the output sets fall below the fidelity threshold in Eq.~\eqref{eq:hp} and leave a detectable signal in $C$.

For attainment, condition the code ensemble on a maximally mixed input half. This event has probability tending to $c_4>0$. The uniform upper bound and the matching unconditional mean force the conditional mean to tend to $L_s$ as well. One sequence of Clifford unitaries thus attains all the limits for any fixed finite set of overheads (Sec.~\ref{app:5.3}).

For Clifford evolution at $s=0$, a detectable signal permits error-free transmission of one classical bit to $C$ with encoding and measurement tailored to the pair~\cite{yoshida}. The growing-message assumption matters. For $a=1$ and odd $k$, a suitable unitary allows recovery from $B'$ and \emph{any} single output (Sec.~\ref{app:5.3}).

\Needspace{19\baselineskip}
\subsection{Pauli superdense coding}
Each of $k$ senders applies a Pauli and sends one qubit~\cite{bennett,feng}. For pure $2k$-qubit resources, exactly the groups with maximally mixed marginals transmit $2k$ bits perfectly, giving a maximum of $\Qex(2k,k)$. Even allowing mixed resources and vanishing average message error, the optimal fraction tends to $c_4$. Small error need not imply small purity defect uniformly in dimension, so we bound Pauli overlaps using nearby maximally entangled states. For biseparable resources the limit is $c_4/2$, attained by a Bell pair times an optimal state (Secs.~\ref{app:1} and~\ref{app:6}).

\Needspace{9\baselineskip}
\section{Outlook}
For prime-power local dimension $q$ and any vanishing tolerance, the limit is $\prod_{j\ge1}(1-q^{-2j})$ (Sec.~\ref{app:7}). For qutrits this gives approximately $87.66\%$, compared with $66/70$ at eight sites~\cite{finitecomp}.

Does a stabilizer state attain $\Qex(n,k)$ at every finite size, as conjectured in Ref.~\cite{finitecomp}?

\par\medskip
\begingroup\small
\noindent\textbf{Acknowledgments.}\quad W.Z. acknowledges support from the Innovation Program for Quantum Science and Technology (2025ZD0300102). X.Z. acknowledges support from the National Key R\&D Program of China (2023YFA1010200), the National Natural Science Foundation of China (12171452 and 12231014), and the Quantum Science and Technology--National Science and Technology Major Project (2021ZD0302902). OpenAI ChatGPT/Codex assisted with drafting, figures, counting arguments, constructions with rank constraints, operational applications, bounds on average and worst-case purity, and computational checks.

\endgroup

\clearpage
\linespread{1}\selectfont
\pdfbookmark[0]{Supplemental Material}{supplement}
\setcounter{section}{0}
\setcounter{equation}{0}
\setcounter{table}{0}
\setcounter{figure}{0}
\renewcommand{\thesection}{S\arabic{section}}
\renewcommand{\theHsection}{sup.\arabic{section}}
\numberwithin{equation}{section}
\renewcommand{\theHequation}{\theHsection.\arabic{equation}}
\renewcommand{\thetable}{S\arabic{table}}
\renewcommand{\thefigure}{S\arabic{figure}}
\renewcommand{\theHtable}{sup.\arabic{table}}
\renewcommand{\theHfigure}{sup.\arabic{figure}}
\fancyhead[R]{\small Supplemental Material}
\begin{center}
  {\LARGE\bfseries Supplemental Material\par}
\end{center}
\newcommand{\suppentry}[1]{%
  \noindent\hyperref[#1]{\makebox[3.1em][l]{\bfseries\ref*{#1}}\nameref*{#1}\nobreak
    \hspace{.6em}\dotfill\hspace{.6em}\pageref*{#1}}\par}
\begingroup
\small
\setlength{\parskip}{2.6pt}
\suppentry{app:1}
\suppentry{app:2}
\suppentry{app:3}
\suppentry{app:4}
\suppentry{app:5}
\suppentry{app:6}
\suppentry{app:7}
\suppentry{app:8}
\suppentry{app:9}
\endgroup
\medskip
\section{The even-qubit bound by weighted counting}\label{app:1}\label{sec:pauli}

Take $n=2k$ and let $\mathcal L_S$ be the good $r$-site extensions of $S$ at zero tolerance. We use the clique bound following Eq.~\eqref{eq:sum}, $t\le m_r=(4^r-1)/3$, at each depth $r\ge2$. Draw $r$ sites independently from a probability vector $x$ on $S^c$. The probability that the draws are distinct and form a good extension is
\begin{equation}\label{eq:draws}
 F_S(x)=r!\sum_{J\in\mathcal L_S}\prod_{i\in J}x_i .
\end{equation}

\paragraph{Concentrating the weights on a clique.}
If $\mathcal L_S$ is empty the bound is trivial. Otherwise choose a maximizer of $F_S$ with as few positive weights as possible. At least $r$ weights are positive. If two such sites were nonadjacent, no monomial would contain both weights. Keeping their sum fixed makes $F_S$ affine in either weight, so moving the full sum to one site can preserve the maximum~\cite{motzkin}. This contradicts minimality. The positive sites therefore form a clique, and the largest weight $x_i$ is at least $1/m_r$.

When $r=2$, distinct draws from this clique always succeed. Thus the five-site bound gives $F_S(x)=1-\sum_jx_j^2\le4/5$. This is a bound for draws with replacement. Even on the complete graph on five sites, two independent uniform draws coincide with probability $1/5$.

\paragraph{Removing one draw.}
Let $h_j$ be the success probability if the first draw is fixed at $j$. Since $j$ can occupy any of $r$ positions, $\partial F_S/\partial x_j=r h_j$. At the optimum, an infinitesimal transfer between two positive coordinates has zero derivative. All corresponding $h_j$ therefore equal their weighted average $\sum_j x_jh_j=F_S(x)$.

Choose the heaviest site $i$ first. The remaining draws must avoid $i$. Conditional on avoiding it, they are independent with $x'_j=x_j/(1-x_i)$ for $j\ne i$. Thus
\begin{equation}\label{eq:condition}
 \begin{aligned} F_S(x)=h_i&=(1-x_i)^{r-1}F_{S\cup\{i\}}(x')
 \\&\le(1-1/m_r)^{r-1}\max_y F_{S\cup\{i\}}(y).\end{aligned}
\end{equation}

Adding $i$ to $S$ leaves one fewer site to draw. Starting at $U_1=1$ and using the clique bound at each step gives $F_S(x)\le U_r$ for every $x$, where
\begin{equation}\label{eq:U}
 U_r=(1-1/m_r)^{r-1}U_{r-1}
 =\frac{\prod_{j=1}^r(1-4^{-j})}{(1-4^{-r})^r}.
\end{equation}

The product telescopes because $1-1/m_r=(1-4^{1-r})/(1-4^{-r})$. Equivalently, $U_r$ is the probability that $r$ independent uniform nonzero vectors in $\F_4^r$ form a basis. After $j$ independent vectors, their span rules out $4^j-1$ choices. See Alon~\cite{alon} for the binary sampling argument, van der Pol \emph{et al.}~\cite[Theorem 4.4]{matroid} for the weighted matroid bound, and Ellis \emph{et al.}~\cite[proof of Theorem 5]{ellis} for the finite-field construction. Here the clique bounds suffice without assuming a matroid representation.

\paragraph{Returning to uniform sets.}
For uniform $x$ on the $N=k+r$ sites, the draws are distinct with probability $(N)_r/N^r$, where $(N)_r=N!/(N-r)!$. Conditional on distinctness, every $r$-set is equally likely. Thus
\[
 \frac{|\mathcal L_S|}{\binom Nr}=\frac{N^r}{(N)_r}F_S(x)
 \le \frac{N^r}{(N)_r}U_r.
\]
Average over $S$ and let $k\to\infty$ at fixed $r$. The prefactor tends to one, giving $\limsup_{k\to\infty}g_{2k}\le U_r$. Sending $r\to\infty$ gives $c_4$, since $(1-4^{-r})^r\to1$. The count uses only the clique bounds for the extension families at depths $2,\ldots,r$, a fact used in Sec.~\ref{sec:decoding}.

\section{Hermitian self-dual codes and stabilizer marginals}\label{app:2}\label{sec:codes}
We give the counts behind Eq.~\eqref{eq:lower} and extend them to the subspaces needed in Sec.~\ref{sec:rankconstruction}. In $V=\F_4^{2m}$ with $h(x,y)=\sum_i x_i y_i^2$, a self-dual code $L=L^\perp$ is an $m$-dimensional subspace on which $h$ vanishes. We count distinct subspaces with labeled coordinates.

\paragraph{Marginal criterion.}
Identify $0,1,\omega,\omega^2$ with $I,X,Z,Y$, where $\omega^2=\omega+1$. The commutation sign of two Pauli strings is $(-1)^{\operatorname{tr}_2 h(x,y)}$ for labels $x,y$, with $\operatorname{tr}_2 z=z+z^2$~\cite{calderbank}. An $\F_2$ basis of $L$ thus gives $2m$ independent commuting generators $P_i$. Their joint projector
\[
 \prod_{i=1}^{2m}\frac{I+P_i}{2}=2^{-2m}\sum_{x\in L}P(x)
\]
has trace one, since only the identity among the signed products $P(x)$ contributes. Tracing out $A^c$ retains precisely the terms with labels in the coordinate subspace $\F_4^A$~\cite{fattal}. Pauli orthogonality gives
\begin{equation}\label{eq:transverse}
 \rho_A=2^{-|A|}I_A\quad\Longleftrightarrow\quad L\cap\F_4^A=\{0\}.
\end{equation}

\paragraph{Counting codes by taking a quotient.}
We need both the count $\mathcal N_m$ of self-dual codes~\cite{harada} and the distribution of their images under dimension reduction. Every nondegenerate Hermitian space of positive dimension has an orthonormal basis. Indeed, if all norms $h(x,x)$ vanished, expansion of $h(x+ay,x+ay)$ would give $\operatorname{tr}_2(a h(y,x))=0$ for all $a$. For $h(y,x)\ne0$ take $a h(y,x)=\omega$ to contradict this. Thus a unit vector exists, and we continue in its orthogonal complement. For $J\subseteq J^\perp$, the quotient $J^\perp/J$ is nondegenerate since $(J^\perp)^\perp=J$.

Fix $v\ne0$ with $h(v,v)=0$ and let $\pi:v^\perp\to v^\perp/\langle v\rangle$. The code $M=\pi(L\cap v^\perp)$ is self-dual in this quotient of dimension $2m-2$. If $v\in L$, taking the quotient removes one dimension. Otherwise $h(\cdot,v)$ is nonzero on $L=L^\perp$, so its kernel in $L$ has dimension $m-1$ and $\pi$ is injective there.

For each $M$, the unique lift containing $v$ is $K=\pi^{-1}(M)$. For a lift avoiding $v$, first choose $J=L\cap v^\perp$ complementary to $\langle v\rangle$ in $K$. Each vector in a fixed basis of $M$ has four representatives, one per multiple of $v$ added to a given lift. The $4^{m-1}$ choices give distinct complements since $\pi|_J$ is bijective. Next choose the line $L/J$ in $J^\perp/J$. Each nonzero coordinate contributes one to the norm, so the isotropic lines in this plane are spanned by $(1,a)$ for the three $a\in\F_4^\times$. Excluding $K/J$ leaves two choices. Each gives a lift avoiding $v$ with $L\cap v^\perp=J$. Hence
\begin{equation}\label{eq:mass}
 \mathcal N_m=(1+2\cdot4^{m-1})\mathcal N_{m-1},\qquad \mathcal N_0=1.
\end{equation}
Thus $\Pr(v\in L)=\mathcal N_{m-1}/\mathcal N_m$ for uniform $L$, and $M$ is uniform conditional on $v\notin L$. Vectors of nonzero norm never belong to $L$.

\paragraph{Counting unitary maps.}
In the graph representation of the main text, $h(Ux,Uy)+h(x,y)=0$ gives unitarity in characteristic two. To count the images of an ordered orthonormal basis, choose successive unit vectors in the remaining orthogonal complement. In dimension $j$ these have odd Hamming weight, giving
\[
 \sum_{\ell\,\mathrm{odd}}\binom j\ell 3^\ell
 =\frac{4^j-(-2)^j}{2}=2^{2j-1}\bigl(1-(-1/2)^j\bigr).
\]
Multiplying over $1\le j\le m$ and dividing by $\mathcal N_m$ gives Eq.~\eqref{eq:lower} with $k=m$.

\paragraph{Single-site measurement.}
For the odd construction, a deterministic measurement of $Z$ leaves the state unchanged. Otherwise choose a generator anticommuting with $Z$, multiply every other such generator by it, and replace it by $Z$ with the observed sign~\cite{aaronson}. Discarding the measured site leaves a pure stabilizer state.

\paragraph{A general subspace.}
The last block in Sec.~\ref{sec:rankconstruction} imposes a support condition on a subspace that need not be spanned by coordinate vectors.

\begin{lemma}\label{lem:transversality}
For a uniform self-dual $L$ in $V$, fix an $m$-dimensional subspace $T$ on which $h$ has rank $d$. Then, uniformly in $m\ge d$,
\begin{equation}\label{eq:anytransverse}
 P_{m,d}:=\Pr(L\cap T=\{0\})
 =p_d\prod_{j=d+1}^m(1+2^{1-2j})^{-1}
 \longrightarrow c_4\quad(d\to\infty).
\end{equation}
\end{lemma}

\begin{proof}
For $d=m$, orthonormal bases in $T$ and $T^\perp$ reduce the count to Eq.~\eqref{eq:lower}. Otherwise take $0\ne v\in T\cap T^\perp$. Trivial intersection requires $v\notin L$. Given this event, $\pi$ is injective on $L\cap v^\perp$ and $\pi^{-1}(T/\langle v\rangle)=T$. Thus $L\cap T=\{0\}$ exactly when $M\cap(T/\langle v\rangle)=\{0\}$. The quotient removes a direction orthogonal to all of $T$, preserving $d$. Conditional uniformity and Eq.~\eqref{eq:mass} give
\[
 P_{m,d}=\Pr(v\notin L)P_{m-1,d}
 =\frac{P_{m-1,d}}{1+2^{1-2m}} .
\]
Iterate to $m=d$, with $p_0=1$. The absolute value of the logarithm of the extra product is at most $\sum_{j>d}2^{1-2j}$, proving uniform convergence.
\end{proof}

\section{Upper bounds under Schmidt-rank constraints}\label{app:3}\label{sec:rank}
To prove the upper bounds in Eq.~\eqref{eq:mps}, count good sets of a pure target $\psi$. We allow the rank constraints to hold on a single pure approximant $\phi$ with $|\langle\phi|\psi\rangle|^2\ge\xi$ for fixed $0<\xi\le1$. For the chain, successive Schmidt decompositions give an open-boundary matrix product representation of $\phi$ with the prescribed bond dimension~\cite{scholl}.

\paragraph{Sequential emission.}
The memory $M$ starts pure and has dimension $2^m$. Each isometry $M\to M\otimes\mathbb C^2$ emits one qubit. Emitted qubits never interact again, and the final memory factors out. The memory bounds every prefix Schmidt rank by $2^m$. Conversely, expanding each right Schmidt basis in the next qubit and the next right Schmidt basis gives an isometry. Extending them to the full memory realizes every such MPS~\cite{schon}. Since $K(\alpha)\le\operatorname{erf}(\alpha)<1$ for finite $\alpha$, a bounded subsequence of $m/\sqrt{k}$ precludes convergence to $c_4$. Sufficiency follows from Sec.~\ref{app:4}.

\paragraph{Width of the allowed band.}
Use the walk $H_j(A)$ from the main text. At a constrained prefix let $X$ be the larger of $A\cap[j]$ and $A^c\cap[j]$, so $2|X|-j=|H_j(A)|$. The Pauli expansion writes $D_X$ as a sum of squared expectations of nonidentity strings supported in $X$, hence it is monotone under inclusion. For a good $A$, equality of complementary purities gives
\[
 1+D_X\le1+D_{A^c}=2^\delta(1+D_A)\le 2^\delta(1+\eps).
\]

Let $\Pi$ project onto the support of $\rho_X^\phi$. Tracing out $j-|X|$ sites gives $\operatorname{rank}\Pi\le\chi\,2^{j-|X|}$. Since $(\Pi\otimes I)|\phi\rangle=|\phi\rangle$, Cauchy--Schwarz yields
\[
 \begin{aligned} \xi&\le|\langle\phi|\psi\rangle|^2\le\tr(\Pi\rho_X^\psi)\\
 &\le\sqrt{\operatorname{rank}\Pi\,\tr[(\rho_X^\psi)^2]}
 \le\sqrt{\chi\,2^{\delta-|H_j(A)|}(1+\eps)}.\end{aligned}
\]
Thus $|H_j(A)|\le h=\lfloor\log_2[\chi(1+\eps)/\xi^2]\rfloor+\delta$. Taking $\phi=\psi$ and $\xi=1$ recovers the exact rank constraint.

\paragraph{Conditioning on a partial set.}
Write $W(A)=|H_k(A)|$ for one cut or $W(A)=\max_j|H_j(A)|$ for the chain. Take $r\to\infty$ with $r=o(\sqrt{k})$. Choose a uniform $(k-r)$-set $S$ and complete it uniformly to $A$. The proofs of Eqs.~\eqref{eq:prod} and \eqref{eq:robust} give $\Pr(D_A\le\eps\mid S)\le c_4+o(1)$ uniformly. If this probability is positive, $\Pr(W(A)\le h+2r\mid S)=1$ by the exchange argument in the main text. Multiplying the bound by this conditional probability and averaging yields
\begin{equation}\label{eq:walkupper}
 \Pr(D_A\le\eps)\le(c_4+o(1))\Pr(W(A)\le h+2r).
\end{equation}

\paragraph{One cut.}
Let $b/\sqrt{k}\to\alpha\in(0,\infty)$ with $b$ a nonnegative integer. For $n=2k$, a uniform $k$-set has $s$ sites in $[k]$ with probability
\[
 \frac{\binom{k}{s}^2}{\binom{2k}{k}}
 =\frac{2e^{-x^2}}{\sqrt{\pi k}}(1+o(1)),\qquad x=\frac{2s-k}{\sqrt{k}}.
\]
Stirling's formula gives uniformity for bounded $x$. Summing over $|2s-k|\le b$ with mesh $2/\sqrt{k}$ gives $\operatorname{erf}(\alpha)$.

\paragraph{All prefixes.}
For the uniform bridge of length $2k$, reflection at the two absorbing boundaries $\pm(b+1)$ gives
\begin{equation}\label{eq:bridge}
 \Pr\bigl(\max_j|H_j(A)|\le b\bigr)=
 \sum_{z\in\mathbb Z}(-1)^z\frac{\binom{2k}{k+z(b+1)}}{\binom{2k}{k}}.
\end{equation}
Place starting points at $2z(b+1)$ with signs $(-1)^z$. Reflection in either boundary pairs opposite signs, so paths reaching a boundary cancel by reflecting up to the last such visit. Only the origin lies inside the band. Counting paths ending at zero now gives the sum, with out-of-range binomials zero.

For fixed $z$, Stirling's formula gives the ratio limit $e^{-z^2\alpha^2}$. For $u=|z|(b+1)\le k$,
\[
 \prod_{i=1}^{u}\frac{k-i+1}{k+i}
 \le\exp\left(-\sum_{i=1}^u\frac{2i-1}{2k}\right)=e^{-u^2/(2k)}.
\]
For large $k$ this is at most $e^{-z^2\alpha^2/8}$, so dominated convergence gives $K(\alpha)$.

\paragraph{Odd lengths.}
Appending an up-step to the uniform walk from $0$ to $-1$ gives a uniform bridge of length $2k+2$ conditioned on its last step being up. Reflection about zero exchanges the two last-step directions and preserves all absolute heights. We can thus drop the conditioning. Appending the step preserves the maximum absolute height, and the heights at times $k$ and $k+1$ differ by one. This difference vanishes on the $\sqrt{k}$ scale.

In Eq.~\eqref{eq:walkupper} both limits apply with $b=h+2r$, since $b/\sqrt{k}\to\alpha$. For $\alpha=0$, compare the one-cut probability with any positive scaled width. For $\alpha=\infty$, use the unrestricted bound in Eq.~\eqref{eq:robust}.

\section{Stabilizer states attaining the two rank bounds}\label{app:4}\label{sec:rankconstruction}
For $n=2k$ and $0<\alpha<\infty$, we construct stabilizer states attaining both limits in Eq.~\eqref{eq:mps}.

\paragraph{Joining codes.}
Two self-dual codes on disjoint external sites, each with $t$ further interface coordinates, yield the external code
\[
 L*L'=\{(x,y):\exists u\in\F_4^t,\ (x,u)\in L,\ (u,y)\in L'\}.
\]
It is isotropic because the two equal interface inner products cancel in characteristic two. If $P,P'$ are the interface images and $z=\dim(P+P')^\perp$, matching imposes $t-z$ independent conditions. Discarding the interface then removes a kernel of dimension $z$, since the words supported entirely on the interface are $P^\perp$ and $(P')^\perp$ by self-duality. The external dimension is therefore half the external length. This proves self-duality and permits repeated joins.

At a join after $j\ge t$ sites the left code has dimension $(j+t)/2$. Setting its interface to zero leaves at least $(j-t)/2$ independent quaternary words, each extended by zeros to the right. Thus at least $j-t$ independent binary stabilizers act within the prefix, confining its marginal to a space of dimension at most $2^t$. For $j<t$ this bound is automatic.

\paragraph{Choice of blocks.}
Draw independent uniform self-dual codes on the physical and interface coordinates of each block. For one cut, use two blocks of $k$ physical sites, with $t$ the largest integer at most $\log_2\chi_k$ of the same parity as $k$. For the chain, set $t=\lfloor\log_2\chi_k\rfloor-1$. Each end block has $t$ physical sites, and each of the $k-t$ interior blocks has two. Every interface has width $t$. Thus all code lengths are even and $t/\sqrt{k}\to\alpha$. Inside an end block, rank is at most $2^t$ by dimension. Moving a cut by one site into an interior block at most doubles rank, giving $2^{t+1}\le\chi_k$.

\paragraph{Propagation through the interfaces.}
Fix a $k$-set $A$ with $W(A)\le t-w$, where $w=\lceil 8\log_2 k\rceil$. Require zero symbols on all physical sites outside $A$. After $j$ physical sites ending at an interface, the tuples of block words satisfying the support and matching constraints project onto an interface subspace. We claim that, simultaneously at all joins with probability $1-o(1)$, the projection is injective and its image has dimension
\begin{equation}
 a_j=(t+H_j(A))/2,\qquad w/2\le a_j\le t-w/2.
 \label{eq:interface}
\end{equation}

Consider a nonfinal block with $p$ physical sites of which $s$ are selected. Write $t_0$ for the incoming width, zero at the first block and $t$ otherwise. Let $U$ be the incoming image, with $U=0$ initially and $H_0(A)=0$. In the block space of dimension $2m=t_0+p+t$, intersect the new code $L$ with
\[
 T=U\oplus\F_4^s\oplus\F_4^t ,
\]
where the middle space occupies only the selected sites. The new interface is the image of $L\cap T$ under projection onto its last $t$ coordinates. By induction $\dim T=m+a_j$, since $\dim U=(t_0+H_{j-p}(A))/2$ and the walk changes by $2s-p$ in the block.

A fixed nonzero vector belongs to $L$ with probability at most $\mathcal N_{m-1}/\mathcal N_m=(2^{2m-1}+1)^{-1}$ by Sec.~\ref{sec:codes}. Conditional on the preceding blocks, a union bound over the $4^{m-a_j}-1$ nonzero vectors of $T^\perp$ bounds the probability of $L\cap T^\perp\ne\{0\}$ by $2\cdot4^{-a_j}$. Otherwise $(L+T)^\perp=L\cap T^\perp=\{0\}$, so $L+T$ is the full space, giving $\dim(L\cap T)=a_j$.

A nonzero kernel under projection onto the outgoing coordinates requires a nonzero word of $L$ in the $(m+a_j-t)$-dimensional part of $T$ with outgoing coordinates zero. Its probability is at most $2\cdot4^{a_j-t}$. The previous injectivity determines the earlier tuple uniquely from its interface value. Summing these bounds over at most $k+1$ joins proves the claim with error $O(k4^{-w/2})$.

\paragraph{Closing the last block.}
Let the last block have $p\ge t$ physical sites, beginning after site $j$. Since $H_{2k}(A)=0$, it selects $s=(p-H_j(A))/2\ge w/2$ sites. The incoming image together with these coordinate directions forms a subspace $S$ of dimension $a_j+s=(t+p)/2$ whose restricted Hermitian form has rank at least $s$. By Lemma~\ref{lem:transversality} the independent last code avoids $S$ except at zero with probability $c_4+o(1)$, uniformly over the incoming image. Injectivity then forces every earlier symbol to vanish. Thus the joined code has no nonzero word supported on $A$, which gives $D_A=0$ by~\eqref{eq:transverse}.

Averaging over $A$ gives some code with good fraction at least $(c_4-o(1))\Pr(W(A)\le t-w)$. Since $w=o(\sqrt{k})$, the two walk limits in Sec.~\ref{sec:rank} give the matching lower bounds.

\paragraph{Odd sizes and endpoints.}
Apply the measurement following Eq.~\eqref{eq:lower} to the $2k+2$ construction at the same $\chi_k$. Measure the last site for the chain or site $k+1$ in the first block for one cut. Each relevant cut undergoes a local projection, so its rank cannot increase. The scaling is unchanged since $\sqrt{k+1}/\sqrt{k}\to1$. At $\alpha=0$ the upper bounds vanish. At $\alpha=\infty$, use monotonicity in $\chi_k$ and let a finite scaled width diverge. Taking the constructed state as its own approximant proves attainability for every fixed $\xi$.

\section{Erasure correction and information scrambling}\label{app:5}\label{sec:channels}

\subsection{Erasure criterion and choice of reference}\label{app:5.1}
In Eq.~\eqref{eq:erase}, exact recovery after losing $E$ is equivalent to $\tr_{E^c}(V|x\rangle\langle y|V^\dagger)=\delta_{xy}\rho_E$ for all logical basis labels $x,y$, where $E^c$ denotes the surviving shares~\cite{grassl,cleve}. Requiring maximally mixed lost shares fixes $\rho_E=2^{-t}I_E$~\cite{finitecomp}. These matrix elements are precisely the blocks of $2^\ell\rho_{RE}$ in the reference basis.

For the lower bound, sampling $R$ and then $E$ uniformly gives each $k$-set exactly $\binom{k}{\ell}$ decompositions. For the state $|\psi\rangle$ constructed in Sec.~\ref{sec:codes}, choose $R$ with at least the mean success fraction. A single success implies $\rho_R=2^{-\ell}I_R$. Thus $|\psi\rangle$ is the Choi state of the isometry with orthonormal columns
\[
 V|x\rangle=2^{\ell/2}(\langle x|_R\otimes I)|\psi\rangle .
\]

\subsection{Pauli average and attainment}\label{app:5.2}
Write $P'=UPU^\dagger$. The OTOC averages $2^{-k}\tr(P'QP'Q)$ over all $P\in\mathcal P(A)$ and $Q\in\mathcal P(D)$, including identities~\cite{hosur,ding}. Averaging $QP'Q$ over $Q$ projects $P'$ onto strings supported in $C$. Since $2^{-k}\tr(P'T)=\langle U|P^{\mathsf T}\otimes T|U\rangle$, Pauli orthogonality gives
\[
 4^a\overline F_{A,D}
 =\sum_{P\in\mathcal P(A),\,T\in\mathcal P(C)}
 |2^{-k}\tr(P'T)|^2 = 2^k\tr\rho_{RC}^2 .
\]

Apply the column formula above with $\ell=k$ to a state attaining $\Qex(2k,k)$, taking a good half as the full reference system. The isometry is now square and hence unitary. If $M_\eps(U)$ counts the pairs with $4^a\overline F_{A,D}\le1+\eps$ over $1\le a<k$, the two omitted halves in the main text give
\begin{equation}\label{eq:otoc-count}
 \Qex(2k,k)-2=\max_U M_0(U)
 \le\max_U M_\eps(U)\le\Qr(2k,k)-2 .
\end{equation}

\subsection{Recovery from a prescribed number of outputs}\label{app:5.3}\label{sec:hp}

Let $R$ be maximally entangled with $A$ and let $B'$ purify the maximally mixed old hole. For fixed $U$, we sample the new radiation $D$ uniformly among sets of $a+s$ outputs and reveal its positions. The remaining hole $C$ has $b=k-a-s$ qubits. At $s=0$, only $\binom{k}{a}\le 2^k$ of the $\frac12\binom{2k}{k}$ balanced cuts occur, a vanishing fraction. Write $\tau_X=I_X/2^{|X|}$. The receiver holds $DB'$ and $\rho_C=\tau_C$. Perfect recovery is equivalent to $\rho_{RC}=\tau_R\otimes\tau_C$~\cite{hayden,yoshida}. We prove Eq.~\eqref{eq:hp} for every $\eta_k\ge0$ tending to zero.

\paragraph{From recovery to overlap.}
Set $\rho=\rho_{RC}$ and $p_{RC}=2^{-(k-s)}(\tr\sqrt\rho)^2$. With squared fidelity, recovery--decoupling duality~\cite[Theorems 2 and 3]{krs} gives $F_{\rm opt}=\max_{\sigma_C}\|\sqrt\rho\sqrt\sigma\|_1^2$ over states $\sigma=\tau_R\otimes\sigma_C$. Since $\tr(\rho\sigma)=2^{-(k-s)}$, two applications of Cauchy--Schwarz give
\[
 \|\sqrt\rho\sqrt\sigma\|_1^2
 \le \|\rho^{1/4}\|_2^2\,\|\rho^{1/4}\sqrt\sigma\|_2^2
 =(\tr\sqrt\rho)\tr(\sqrt\rho\,\sigma)\le\sqrt{p_{RC}} .
\]
Thus $F_{\rm opt}\ge1-\eta_k$ implies $p_{RC}\ge1-2\eta_k$.

\paragraph{Restricting the extensions.}
This overlap condition can be counted for any pure state on $2k$ qubits. Fix $r\ge2$. Sample $b-r$ outputs $C_0$ uniformly, then complete them to $C$ with $r$ of the remaining $N=a+s+r$ outputs. For $S=R\cup C_0$, the dimension ratio in Sec.~\ref{app:6.2} is now $d=4^{r+s}$ since $|S|=k-s-r$. The same proof uses a maximally entangled comparison state on the cut $RC|(RC)^c$, with Schmidt rank $2^{k-s}$. At each depth $j=2,\ldots,r$, the clique size is therefore at most $m_{s+j}=(4^{s+j}-1)/3$ for all sufficiently large $k$. Put uniform weights on the $N$ candidates and zero elsewhere in Sec.~\ref{app:1}. The conditional fraction is at most
\[
 \frac{N^r}{(N)_r}\prod_{j=2}^r(1-1/m_{s+j})^{j-1}
 =\frac{N^r}{(N)_r}\frac{\prod_{j=s+1}^{s+r}(1-4^{-j})}{(1-4^{-s-r})^r}.
\]
Average over $C_0$, then take $k\to\infty$ followed by $r\to\infty$. This gives the uniform upper bound $L_s+o(1)$. The product $L_s$ also occurs as the limiting full-row-rank probability for uniform $r\times(r+s)$ matrices over $\F_4$~\cite[Eqs.~(1) and (2)]{fulman} and in the finite-field construction of Ref.~\cite[proof of Theorem 10]{ellis}.

To bound the rounding error in Eq.~\eqref{eq:hp}, put $P_m=\prod_{j=1}^m(1-4^{-j})$. Applying $\prod_i(1-x_i)\ge1-\sum_i x_i$ to the tail gives
\[
 P_m\left(1-\frac{4^{-m}}{3}\right)\le L_0=c_4\le P_m,\qquad L_1=\tfrac43L_0.
\]
Already $m=10$ gives $0.6885375<L_0<0.6885378$ and $0.9180500<L_1<0.9180504$. Thus the percentages round to $68.85\%$ and $91.81\%$, respectively.

\paragraph{Attainment under the unitarity constraint.}
For the random code $L$ of Sec.~\ref{app:2}, let $p_{k,s}$ be the probability that a fixed $(k-s)$-set $X$ is maximally mixed, so $p_{k,0}=p_k$ in Eq.~\eqref{eq:lower}. Conditional on this event, $J=L\cap\F_4^{X^c}$ has dimension $s$ since projection onto $X$ is surjective by self-duality. For $s\ge1$, adding $i\in X^c$ preserves maximal mixing exactly when $J$ projects nontrivially onto $i$, or $e_i\notin J^\perp$ within $\F_4^{X^c}$. By the same projection argument for $X\cup\{i\}$, this is precisely the dimension drop from $s$ to $s-1$ in the complementary intersection. The conditional law of $J$ is invariant under all Hermitian unitaries on $X^c$, which act transitively on unit vectors. Writing $u_j=(4^j-(-2)^j)/2$ for their number in dimension $j$, the quotient $J^\perp/J$ has dimension $k-s$, with $4^s$ lifts per unit vector. Hence
\[
 \frac{p_{k,s-1}}{p_{k,s}}
 =1-\frac{4^s u_{k-s}}{u_{k+s}}
 =\frac{1-4^{-s}}{1-(-1/2)^{k+s}},
 \qquad p_{k,s}\longrightarrow L_s .
\]
Fix the reference half $I=RB'$ and let $q_L$ be the fraction of $C$ with $\rho_{RC}=\tau_{RC}$. Then $\E q_L=p_{k,s}$ and $q_L\le L_s+o(1)$ even when $I$ is not maximally mixed. Since $\Pr(\rho_I=\tau_I)=p_k\to c_4>0$, the conditional mean given $\rho_I=\tau_I$ also tends to $L_s$. Reshaping across $I$ thus gives the required unitary. It is Clifford because the stabilizer projects bijectively onto the Pauli labels on $I$.

\paragraph{Typicality and simultaneous attainment.}
Write $\mathcal I=\{\rho_I=\tau_I\}$ and let $X_s$ be $q_L$ for overhead $s$ in the ensemble conditioned on $\mathcal I$. It is the fraction of output sets allowing perfect recovery. For fixed $s$ the preceding argument gives a deterministic bound $X_s\le u_{k,s}$ with $u_{k,s}\to L_s$ and $\E[X_s\mid\mathcal I]\to L_s$. For each $\zeta>0$, Markov's inequality gives
\[
 \Pr\bigl(u_{k,s}-X_s\ge\zeta\mid\mathcal I\bigr)
 \le \frac{u_{k,s}-\E[X_s\mid\mathcal I]}{\zeta}\longrightarrow0.
\]
For any fixed finite set of overheads, take the same message positions and let the message and remaining hole grow for each overhead. The conditioning event and the reshaped unitary are common to them all. A union bound gives joint convergence in probability, so one sequence of Clifford unitaries achieves all these limits, including $L_0$ and $L_1$ when both are requested. This probability refers specifically to the conditioned ensemble of labeled Hermitian self-dual codes.

\paragraph{A fixed error tolerance.}
For $s=0$, $k-a\ge2$ and $0\le\eta<1/6144$, the same argument gives the finite bound
\begin{equation}\label{eq:hp-fixed}
 \Pr_D(F_{\rm opt}\ge1-\eta)\le\frac45\,\frac{a+2}{a+1}
\end{equation}
for every $U$. Indeed, fix $k-a-2$ outputs in $C_0$ and complete $C$ by a pair among $a+2$ candidates. A qualifying pair has $p_{RC}\ge1-2\eta$. At depth $r=2$ the dimension ratio is $d=16$. A clique of six qualifying vertices would require $2\eta\ge3/(32\cdot16\cdot18)=1/3072$ by Sec.~\ref{app:6.2}. Hence the success probability for two independent uniform draws, counting a repeated vertex as failure, is at most $4/5$ by Sec.~\ref{sec:pauli}. Divide by the probability $(a+1)/(a+2)$ of distinct draws and average over $C_0$. For $a\ge4$ this gives a strictly positive failure fraction of at least $(a-3)/[5(a+1)]$, which tends to $1/5$ as $a\to\infty$. Equation~\eqref{eq:hp} gives the sharp limiting fraction for vanishing error.

\paragraph{A classical bit on the remaining outputs.}
For a Clifford, failure of exact recovery means that some nonidentity Pauli $P$ on $A$ evolves to a signed Pauli $T$ supported on $C$~\cite[Theorem 1]{yoshida}. See also the subset information criterion for additive graph codes~\cite[Theorem 4]{gheorghiu}. Send either of two product eigenstates of $P$ with opposite eigenvalues. Multiply the local Pauli outcomes and include the sign of $T$ to read the bit without error. Both choices may depend on the pair.

The growth of $a$ in Eq.~\eqref{eq:hp} is essential. For odd $k$, the $[[k,1,k;k-1]]$ entanglement-assisted codes of Lai and Brun~\cite[Theorem 1]{lai} correct any $k-1$ known erasures. With $a=1$ and $s=0$, any one output together with $B'$ then suffices.

\section{Pauli superdense coding}\label{app:6}\label{sec:decoding}

\subsection{Reduction to pure states}\label{app:6.1}
For each sender group $A$, let $p_A$ be the optimal joint decoding probability for equiprobable messages~\cite{bennett,feng}. The receiver knows $A$ but receives no label identifying a pure component. Fix an optimal decoder for each group with $p_A\ge1-\eta_k$, where $\eta_k\to0$. Since each fixed decoder's error is linear in the resource, some pure component has mean error at most $\eta_k$ over these groups. Markov's inequality retains at least a fraction $1-\sqrt{\eta_k}$ at error $\sqrt{\eta_k}$ or less. At zero error every group survives. For biseparable mixtures use a decomposition into pure products, allowing different cuts for different components.

\subsection{A clique bound from the decoding probability}\label{app:6.2}
In complete Schmidt bases write $|\psi\rangle=\sum_i\sqrt{\mu_i}|ii\rangle$ and $|\Phi_A\rangle=2^{-k/2}\sum_i|ii\rangle$. The optimal success formula~\cite{finitecomp,feng} and Cauchy--Schwarz give
\begin{equation}\label{eq:sender-score}
 p_A=2^{-k}\Big(\sum_i\sqrt{\mu_i}\Big)^2
 =|\langle\Phi_A|\psi\rangle|^2\le 2^{-k}\operatorname{rank}\rho_A .
\end{equation}

For pure states let $\eta\to0$ be the allowed error. Fix $r\ge2$ and $|S|=k-r$. Join $i,j\notin S$ if some $A\supseteq S\cup\{i,j\}$ has $p_A\ge1-\eta$. For each edge in a clique of size $t\ge2$, choose such an $A$. Then $\|\psi-\Phi_A\|^2=2(1-\sqrt{p_A})\le2\eta$, and $\Phi_A$ is maximally mixed on $S\cup\{i,j\}$. In a common basis on $S$ this gives isometries $W_{ij}$ with
\[
 |\Phi_A\rangle=K^{-1/2}\sum_u |u\rangle\otimes W_{ij}|u\rangle,
 \qquad K=2^{k-r}.
\]

Fix one such $W$. The triangle inequality gives $\|W-W_{ij}\|_{\mathrm F}\le2\sqrt{2K\eta}$. On the clique take the $b=1+3t$ errors in Eq.~\eqref{eq:sum}. For distinct $E,F$, choose an edge covering the support of $E^\dagger F$. By Eq.~\eqref{eq:orth}, $W_{ij}^\dagger E^\dagger F W_{ij}=0$, hence $\|W^\dagger E^\dagger F W\|_{\mathrm F}\le2\|W-W_{ij}\|_{\mathrm F}$. Now $Q=\sum_E EWW^\dagger E^\dagger$ has trace $bK$ in dimension $dK$ with $d=4^r$. Thus
\[
 \frac{b^2}{d}\le\frac{\tr Q^2}{K}
 =\frac1K\sum_{E,F}\|W^\dagger E^\dagger F W\|_{\mathrm F}^2
 \le b+32b(b-1)\eta .
\]

A clique of size $(d-1)/3+1$ would give $b=d+3$, forcing $\eta\ge3/[32d(b-1)]$. For fixed $r$ and $\eta\to0$ this excludes such cliques at every depth from $r$ down to $2$. Section~\ref{sec:pauli} now applies to the qualifying groups. Letting $k\to\infty$ and then $r\to\infty$ gives the upper bound $c_4$, attained asymptotically at zero error by Sec.~\ref{sec:codes}.

\subsection{Biseparable resources}\label{app:6.3}
For a pure product across two nonempty blocks, if the smaller block has $m$ sites including $s$ senders, the Schmidt rank is at most $2^{\min(s,m-s)+\min(k-s,k-m+s)}=2^{k-|2s-m|}$. Equation~\eqref{eq:sender-score} thus forces $m=2s=2j$ for $p_A>1/2$. The Schmidt coefficients factor, so the success probabilities multiply. The larger block must qualify on its own, and $k-j\ge k/2$. The qualifying fraction is therefore at most
\[
 \frac{\binom{2j}{j}\binom{2k-2j}{k-j}}{\binom{2k}{k}}\,(c_4+o(1))
 \le\frac{k}{2k-1}(c_4+o(1)).
\]

The binomial ratio is largest at $j=1$ because $\binom{2j+2}{j+1}/\binom{2j}{j}=4-2/(j+1)$ increases with $j$. The Bell-pair construction in the main text gives $kg_{2k-2}/(2k-1)\to c_4/2$.

\section{Higher local dimension}\label{app:7}\label{sec:higher}

\paragraph{Upper bound for every integer $q\ge2$.}
Use $D_A=q^{|A|}\tr\rho_A^2-1$ and the single-site Weyl basis $X^a Z^b$ with $X|j\rangle=|j+1\bmod q\rangle$, $Z|j\rangle=e^{2\pi i j/q}|j\rangle$. Tensor products of these operators are orthogonal in the Hilbert--Schmidt inner product. Parseval's identity, with each local operator of squared norm $q$, gives the analogue of Eqs.~\eqref{eq:w}--\eqref{eq:growth},
\[
 Z(Y)=1+D_{S\cup Y}=q^{2(|Y|-r)-\delta}(1+D_{(S\cup Y)^c}),
 \qquad Z(Y\cup\{i\})\le q^2 Z(Y)
\]
for $i\in S^c\setminus Y$. On the $(r+1)$st layer $Z(Y)\ge q^{2-\delta}\ge2$ for both parities.

Set $b=(1-q^{-2}+\eta)r$ with $0<\eta<q^{-2}$. In the range of Eq.~\eqref{eq:tail} the deletion estimate becomes $M_{s-1}\le q^2(1-b/s)M_s\le M_s/(1+\eta)$. Hence $M_{r+1}=o(1)$ and, whenever a good extension exists, Eq.~\eqref{eq:mark} still gives $f_{r+1}=o(1)$ for every $\eps\to0$, including $\eps=0$. The double count in Eqs.~\eqref{eq:pair}--\eqref{eq:prod} is dimension independent. Since $1-b/(r-j+2)\to q^{-2}-\eta$ for fixed $j$, letting $\eta\downarrow0$ and then $m\to\infty$ bounds the limsup of the optimal fraction by $c_{q^2}=\prod_{j\ge1}(1-q^{-2j})$.

\paragraph{Attainment for prime powers.}
For $q=p^\ell$ with $p$ prime, take $h(x,y)=\sum_i x_i y_i^q$ on $\F_{q^2}^{2k}$. In an $\F_q$-basis $1,\omega$, write $x=a+\omega b$, $y=a'+\omega b'$. Subtracting $h(y,x)$ from $h(x,y)$ shows that Hermitian orthogonality implies $\sum_i(b_i a'_i-a_i b'_i)=0$. Taking the field trace to $\F_p$ gives the commutation condition for Pauli operators over $\F_q$~\cite{ash}. A Hermitian self-dual code $L$ therefore labels $q^{2k}$ commuting operators up to phase. As in Sec.~\ref{sec:codes}, a joint eigenstate is maximally mixed on $A$ if and only if $L$ contains no nonzero word supported in $A$.

Let $N_b(d)$ count vectors with $h(x,x)=b$ in dimension $d$. A nonzero field norm has $q+1$ preimages, and only zero has norm zero. Scaling shows that the $N_b(d)$ agree for all nonzero $b$. Separating the last coordinate yields $N_b(d+1)=N_b(d)+(q+1)\sum_{c\ne b}N_c(d)$. Thus $N_0(d)-N_1(d)=(-q)^d$, and $N_0(d)+(q-1)N_1(d)=q^{2d}$ gives
\[
 N_0(d)=\frac{q^{2d}+(q-1)(-q)^d}{q},
 \qquad N_1(d)=\frac{q^{2d}-(-q)^d}{q}.
\]

The quotient count in Sec.~\ref{sec:codes} extends directly. A nondegenerate Hermitian space has an orthonormal basis by the same trace argument and surjectivity of the norm. Fix a nonzero isotropic $v$. Each quotient code has one lift containing $v$. For a lift avoiding $v$, there are $q^{2(k-1)}$ choices of complement. In the resulting Hermitian plane the isotropic lines (those with zero norm) are spanned by $(1,a)$ with $a^{q+1}=-1$. Excluding the original line leaves $q$ choices. Thus the number $H_k$ of self-dual codes obeys~\cite{rainscodes}
\[
 H_k=(1+q^{2k-1})H_{k-1},\qquad H_0=1.
\]

For a fixed half $A$, the desired codes are graphs of maps $U$ satisfying $h(Ux,Uy)=-h(x,y)$. Multiplication by a fixed scalar of norm $-1$ gives a bijection from unitary maps to these maps. Counting ordered orthonormal bases gives the success probability
\[
 \frac{\prod_{j=1}^k N_1(j)}{\prod_{j=1}^k(q^{2j-1}+1)}
 =\frac{\prod_{j=1}^{\lfloor k/2\rfloor}(1-q^{-2j})}
 {\prod_{j=\lceil k/2\rceil+1}^k(1+q^{1-2j})}\longrightarrow c_{q^2}.
\]
Averaging yields the even lower bound. Measuring one site of a $(2k+2)$-party state in the computational basis gives the odd lower bound as in Sec.~\ref{sec:codes}. This measures $\ell$ commuting phase operators over $\F_p$ and preserves the stabilizer property.

\section{Bounds at fixed tolerance}\label{app:8}\label{sec:delete}

For fixed $\eps>0$, the marking parameter in the main text cannot satisfy both $\lambda\to\infty$ and $\lambda\eps\to0$. Instead we compare two estimates for the probability of recovering an ordered list of deleted sites. Fix the parity, set $\theta=2^{-\delta}$ and first assume $0\le\eps<\theta$.

\paragraph{Recovering deleted sites.}
For a fixed state let $G$ be its good fraction among all $k$-sets. Fix $m\ge1$, take $h=\lfloor\sqrt{k}\rfloor$ and $L=k+m+h$. Choose a uniform $L$-set $T$ of the physical sites, a uniform $(k+m)$-set $B\subseteq T$, and a uniform ordered list $(z_1,\ldots,z_m)$ of distinct sites of $B$. The remainder $A=B\setminus\{z_1,\ldots,z_m\}$ is uniform, so it is good with probability $G$.

For each nonempty support $W$, let $v_W$ be the sum of $|\langle E\rangle_\psi|^2$ over strings with support exactly $W$. The Pauli expansion and equality of complementary purities give
\begin{equation}\label{eq:paulipure}
 1+D_Y=1+\sum_{\varnothing\ne W\subseteq Y}v_W
 =2^{2|Y|-n}(1+D_{Y^c}).
\end{equation}
Thus $D_Y\ge\theta4^s-1\ge1$ when $|Y|=k+s$, $s\ge1$. Given $B$, prepare a table independently of the list. For each $Y\subseteq B$ of size above $k$, draw a support $W_Y\subseteq Y$ with probability $v_{W_Y}/D_Y$, independently across rows.

Start with $Y=B$. Inspect the remaining entries $z_i$ in increasing order of their original indices. Remove the first one in $W_Y$ from $Y$ and from the list, then restart with the new row. If none matches, stop with failure. Given a good $A$ and the ordered deletion sequence, each step uses a fresh row. Failure means $W_Y\subseteq A$, of probability $D_A/D_Y$. The probability of a good remainder and $m$ matches is therefore at least
\begin{equation}\label{eq:hits}
 G\prod_{s=1}^m\left(1-\frac{\eps}{\theta4^s-1}\right).
\end{equation}

\paragraph{One index per entry.}
For each $i$ maintain a separate list. Whenever $z_i$ is checked, append the sites of the current support in increasing order, skipping repeats. At its first match record the index of $z_i$ in that list. For example, with $(z_1,z_2)=(5,3)$ and consecutive supports $\{1,3\}$ and $\{1,5\}$, the second entry matches at index $2$. The first list grows to $(1,3,5)$, so the record is $(3,2)$.

Given $B$, the table and the record, rebuild the lists in the same order. A match occurs exactly when the list first reaches the recorded index. The site at that index determines the next row, so this recovers the entire sequence. Each time $z_i$ is checked without matching, a successful round removes an entry with a larger index. Thus $z_i$ encounters at most $m-i+1$ supports.

\paragraph{A simultaneous bound on support unions.}
Set $p=(1-k^{-1/4})/4$ and $a_j=L(1-p^j)$. Fix $T$ containing some good $k$-set. Equation~\eqref{eq:paulipure} bounds the growth per added site by four, so $1+D_T\le4^{m+h}(1+\eps)$. We claim that, with probability $1-o(1)$ over $B$ and the table, any $j$ distinct rows have support union of size at most $a_j$, simultaneously for $1\le j\le m$.

Order the sites of $B$ and label each row by the ranks omitted from this ordering. There are $R=\sum_{\ell=0}^{m-1}\binom{k+m}\ell$ labels, independent of $B$. Fix $j$ distinct labels and candidate supports $W_1,\ldots,W_j$ with union $U$. Given $B$, their joint probability is at most $\mathbf1_{U\subseteq B}\prod_i v_{W_i}$ since $D_Y\ge1$. If $|U|>a_j$, all $h$ sites discarded from $T$ must miss $U$ for it to lie in $B$, so $\Pr(U\subseteq B)\le p^{jh}$. Summing over candidates and labels bounds the exceptional probability by
\begin{equation}\label{eq:rare}
 \sum_{j=1}^m(R D_T p^h)^j
 \le\sum_{j=1}^m[R(1+\eps)4^m(1-k^{-1/4})^h]^j=o(1).
\end{equation}

Indeed $R$ grows at most polynomially for fixed $m$, whereas $(1-k^{-1/4})^h\le e^{-hk^{-1/4}}$. Off this event each list has at most $a_{m-i+1}$ sites. Given $B$ and the table, the $(k+m)_m=(k+m)!/k!$ sequences are equiprobable and at most $\prod_j a_j$ are recoverable. When $T$ contains no good $k$-set, the event bounded in Eq.~\eqref{eq:hits} is impossible. Thus
\begin{equation}\label{eq:delete}
 G\prod_{s=1}^m\left(1-\frac{\eps}{\theta4^s-1}\right)
 \le\frac{L^m}{(k+m)_m}\prod_{j=1}^m(1-p^j)+o(1).
\end{equation}

\paragraph{Consequences for fixed tolerance.}
Maximize over the state and let $k\to\infty$ at fixed $m$. Then $L^m/(k+m)_m\to1$ and $p\to1/4$. Sending $m\to\infty$ yields
\begin{equation}\label{eq:smallfixed}
 \limsup_{k\to\infty}g_{2k+\delta}(\eps)
 \le\frac{c_4}{\prod_{s\ge1}[1-\eps/(\theta4^s-1)]}
 =c_4+O(\eps)\quad(\eps\downarrow0).
\end{equation}

The denominator differs from one by at most $\sum_{s\ge1}\eps/(\theta4^s-1)=O(\eps)$. For the strict gap, use just the first round. Outside the exception in Eq.~\eqref{eq:rare}, at least $Lp-h$ sites of $B$ lie outside $W_B$. All $m$ deletions miss this support with probability at least $(\lfloor Lp-h\rfloor)_m/(k+m)_m=4^{-m}-o(1)$. Comparing with the first hit probability conditional on a good remainder gives
\begin{equation}\label{eq:fixed}
 \limsup_{k\to\infty}g_{2k+\delta}(\eps)
 \le\frac{1-4^{-m}}{1-\eps/(\theta4^m-1)}<1
 \qquad(0\le\eps<\theta-4^{-m}).
\end{equation}

Such an $m$ exists for each $\eps<\theta$. At $(\delta,\eps,m)=(0,3/5,1)$ the bound is $(1-1/4)/(1-1/5)=15/16$.

For $\eps>\theta$, we use the purity moments of a Haar-random state~\cite{giraud}. With $a=2^k$ and $z=2^{k+\delta}$,
\[
 \E D_A=\frac{a^2-1}{az+1}\to\theta,\qquad
 \operatorname{Var}D_A=\frac{2a^2(a^2-1)(z^2-1)}{(az+1)^2(az+2)(az+3)}\to0.
\]

Section~\ref{sec:tradeoffs} uses these moments to control all balanced cuts simultaneously.
\clearpage
\section{Perfect cuts versus mean and worst-case purity}\label{app:9}\label{sec:tradeoffs}

For either parity, a single sequence of pure stabilizer states can asymptotically maximize the fraction of perfect cuts and minimize mean purity. Asymptotically minimizing the largest defect forces the perfect fraction to vanish.

Fix $n=2k+\delta$ with $\delta\in\{0,1\}$ and $\theta=2^{-\delta}$. For a pure state $\psi$, write
\[
 d_s=\E_{|Y|=k+s}D_Y,\qquad D_{\max}=\max_{|A|=k}D_A,\qquad
 X=\Pr_{|A|=k}(D_A=0),
\]
with sets sampled uniformly at each size. The mean purity~\cite{facchi} is $2^{-k}(1+d_0)$, with $d_0=\bar D$ in the main text. We first prove
\begin{equation}\label{eq:defect-limits}
 \lim_{k\to\infty}\min_\psi d_0
 =\lim_{k\to\infty}\min_\psi D_{\max}=\theta .
\end{equation}

\paragraph{Upper bounds from Haar states.}
For fixed $\xi>0$ and large $k$, the moments in Sec.~\ref{sec:delete} give $|\E_\psi D_A-\theta|<\xi/2$ and $\operatorname{Var}_\psi D_A=O(4^{-k})$. Chebyshev's inequality and a union bound yield
\begin{equation}\label{eq:haar-all}
 \Pr_\psi\!\left(\max_{|A|=k}|D_A-\theta|>\xi\right)
 \le \binom{2k+\delta}{k}\frac{4\operatorname{Var}_\psi D_A}{\xi^2}
 =O_\xi(k^{-1/2}),
\end{equation}
since $\binom{2k+\delta}{k}=O(4^k/\sqrt{k})$. This bounds both minima from above and gives $g_{2k+\delta}(\eps)=1$ for every fixed $\eps>\theta$ and all sufficiently large $k$.

For Haar states, $X=0$ almost surely. Indeed, write $\psi=z/\|z\|$ for a standard complex Gaussian vector $z$. A perfect cut requires $z^\dagger Z_i z=0$ at every site $i\in A$. This nontrivial polynomial equation defines a null set for each $i$, and the union over sites is finite.

\paragraph{Lower bound on the mean.}
Choose a minimizer of $d_0$, so $d_0=O(1)$ by Eq.~\eqref{eq:haar-all}. For $|Y|=k+s$, Eq.~\eqref{eq:paulipure} gives $1+D_Y=\theta4^s(1+D_{Y^c})$. Adding a site shrinks the complement and cannot increase its defect. Thus $1+D_Y$ grows by at most a factor of four per site. Averaging over uniform nested sets gives
\[
 \theta4^s-1\le d_s\le4^s(1+d_0)-1\qquad (0\le s\le k+\delta).
\]

Fix $m\ge1$ and use the nested sets $B\subset T$ of Sec.~\ref{sec:delete}, with $|B|=k+m$, $|T|=L=k+m+h$, $h=\lfloor\sqrt k\rfloor$, and $p=(1-k^{-1/4})/4$. If $W\subseteq T$ has size greater than $a_1=L(1-p)$, each of the $h$ uniform deletions misses $W$ with probability at most $1-a_1/L=p$ conditional on survival so far. Summing $v_W\ge0$ and averaging over $T$ bounds their contribution to $d_m$ by
\[
 p^h d_{m+h}\le4^m(1+d_0)(1-k^{-1/4})^h=o(1).
\]
For $|W|\le a_1$, at least $k+1$ sites remain before each of the next $m$ deletions. Conditional on survival, each deletion therefore misses $W$ with probability at least $q_k=1-a_1/(k+1)\to1/4$. The final $k$-set is uniform, so
\begin{equation}\label{eq:retained-mean}
 d_0\ge q_k^m[d_m-o(1)]\ge q_k^m[\theta4^m-1-o(1)]
\end{equation}
for large $k$. Taking $k\to\infty$ gives $\liminf d_0\ge\theta-4^{-m}$. Letting $m\to\infty$ and using $D_{\max}\ge d_0$ proves Eq.~\eqref{eq:defect-limits}.

For approximate $k$-uniformity~\cite{guo,ningScott,ningShadow}, $D_A=2^k\|\rho_A-I_A/2^k\|_2^2$, so the optimal worst-case Hilbert--Schmidt distance is $2^{-k/2}\sqrt{\min_\psi D_{\max}}\sim 2^{-(k+\delta)/2}$.

\paragraph{A single sequence attaining the optimal mean and count.}
In the stabilizer construction of Sec.~\ref{sec:codes}, $D_A$ counts nonidentity stabilizers supported in $A$ by Pauli orthogonality. At length $2m$ only even-weight words occur. Each nonzero even-weight word belongs to a uniformly sampled labeled Hermitian self-dual code $L$ with probability $(2^{2m-1}+1)^{-1}$ by Eq.~\eqref{eq:mass}.

For $n=2k$, a fixed $A$ supports $\sum_{j\ {\rm even}}\binom{k}{j}3^j=(4^k+(-2)^k)/2$ even-weight labels including zero. Hence
\begin{equation}\label{eq:mean-even-code}
 \E_L d_0=\frac{(4^k+(-2)^k)/2-1}{2^{2k-1}+1}\longrightarrow 1 .
\end{equation}
For $n=2k+1$, measure $Z$ at site $i$ of the length-$2k+2$ construction and discard $i$. Only words with $I$ or $Z$ at $i$ survive. No word has weight one, so $\rho_i=I/2$ and the outcomes are equiprobable. Deletion is injective on the surviving words since a collision would give a weight-one difference. The outcome affects only signs. For each of the $4^k$ labels on $A$, put $I$ elsewhere except at $i$, where exactly one of $I,Z$ gives even total weight. Excluding zero yields
\begin{equation}\label{eq:mean-odd-code}
 \E_L d_0=\frac{4^k-1}{2^{2k+1}+1}\longrightarrow\frac12 .
\end{equation}

For even $n$, $\E_L X=p_k$. For odd $n$, measuring $i$ preserves each perfect cut with $A\cup\{i\}$ on one side, so $\E_L X\ge p_{k+1}$. Since $p_k,g_n\to c_4$ and $X\le g_n$, we have $\E_L X\to c_4$ for either parity. Combining with Eqs.~\eqref{eq:defect-limits}, \eqref{eq:mean-even-code}, and~\eqref{eq:mean-odd-code} gives
\begin{equation}\label{eq:joint-code}
 \E_L\!\left[(g_n-X)+(d_0-\min_\psi d_0)\right]\longrightarrow0 .
\end{equation}
Both gaps are nonnegative, so they vanish jointly in probability by Markov's inequality. Choosing a code at each size with sum of gaps at most its expectation gives a deterministic sequence with $X/g_n\to1$ and $(1+d_0)/(1+\min_\psi d_0)\to1$. These limits do not require exact optimality at finite size~\cite{finitecomp}.

\paragraph{Cost in the worst cut.}
Whenever $X\to c_4$ and $d_0\to\theta$, $\E_A[D_A\mid D_A>0]=d_0/(1-X)\to\theta/(1-c_4)$. More generally, for $\eps_k\ge0$ tending to zero, set $p=\Pr_{|A|=k}(D_A\le\eps_k)$. Splitting the mean at $\eps_k$ gives
\begin{equation}\label{eq:worst-vs-fraction}
 \min_\psi d_0\le d_0\le p\eps_k+(1-p)D_{\max}.
\end{equation}
If $D_{\max}\to\theta$, then $p(D_{\max}-\eps_k)\le D_{\max}-\min_\psi d_0\to0$, so $p\to0$ since $\theta>0$. Conversely, $p\to c_4$ implies $\liminf D_{\max}\ge\theta/(1-c_4)$. Whether this bound is attainable remains open.

\clearpage
\pdfbookmark[0]{References}{references}
\fancyhead[R]{\small References}

\end{document}